\documentclass[11pt,a4paper]{article}
\usepackage[margin=24mm,top=22mm,bottom=24mm]{geometry}
\usepackage[T1]{fontenc}
\usepackage{newtxtext,newtxmath}
\usepackage{graphicx,booktabs,microtype,xcolor}
\usepackage[super,sort&compress]{natbib}
\usepackage[font=small,labelfont=bf,labelsep=space]{caption}
\usepackage{titlesec}
\usepackage[hidelinks]{hyperref}
\renewcommand{\figurename}{Fig.}
\titleformat{\section}{\large\bfseries}{}{0pt}{}
\titleformat{\subsection}{\normalsize\bfseries}{}{0pt}{}
\titlespacing*{\section}{0pt}{12pt}{4pt}
\titlespacing*{\subsection}{0pt}{9pt}{3pt}
\newcommand{\ms}{\ensuremath{\,M_\odot}}
\newcommand{\arich}{$\alpha$-rich}
\newcommand{\apoor}{$\alpha$-poor}
\newcommand{\cn}{[C/N]}
\newcommand{\mh}{\ensuremath{[\mathrm{M/H}]}}
\newcommand{\feh}{\ensuremath{[\mathrm{Fe/H}]}}
\newcommand{\method}[2]{Methods, \hyperref[sec:#1]{\textit{#2}}}
\hypersetup{pdfauthor={Jiadong Li, Han-Yuan Zhang, Hans-Walter Rix, Yuan-Sen Ting, Yu-Ting Wang, and Na'ama Hallakoun}}
\begin{document}
\begingroup
\linespread{0.975}\selectfont
\begin{center}
{\LARGE\bfseries Mass transfer from red giants makes\\[3pt]
old $\alpha$-rich stars appear young\par}

\vspace{6pt}
Jiadong Li\textsuperscript{1}, Han-Yuan Zhang\textsuperscript{1}, Hans-Walter Rix\textsuperscript{1},\\
Yuan-Sen Ting\textsuperscript{2,3,1,4}, Yu-Ting~Wang\textsuperscript{1}, and Na'ama~Hallakoun\textsuperscript{5}\\[3pt]
{\small
\textsuperscript{1}Max Planck Institute for Astronomy, Heidelberg, Germany\\
\textsuperscript{2}Department of Astronomy, The Ohio State University, Columbus, OH, USA\\
\textsuperscript{3}Center for Cosmology and AstroParticle Physics, The Ohio State University, Columbus, OH, USA\\
\textsuperscript{4}Asia School of Business, No. 1 \& 11, Jalan Dato Onn, 50480 Kuala Lumpur, Malaysia\\
\textsuperscript{5}Department of Particle Physics and Astrophysics, Weizmann Institute of Science, Rehovot, Israel\par}
\end{center}
\section*{Abstract}
\noindent\textbf{The Milky Way's old thick disc contains $\alpha$-rich stars whose present-day masses imply ages of only a few billion years. These apparently young stars may be old but have gained mass from red giants through stable transfer, which could leave the donor star's core as a white dwarf in a wide orbit. We test this prediction with Gaia DR4 astrometric orbits for a LAMOST sample of apparently young $\alpha$-rich turn-off stars and subgiants with precise age estimates. After correcting for missed orbits, we find companions with periods of 316--1,778~days around 22 per cent of these stars, compared to 4 per cent of older $\alpha$-rich stars. The mass distribution of these unseen companions peaks sharply at {\boldmath$\sim 0.5\ms$}. Their masses suggest that they are white dwarfs, left after giants lost their envelopes near the red giant branch tip. The age of the thick disc and the apparent ages of the mass gainers together constrain the initial masses of the donors. For a 12~Gyr thick disc, these two clocks point to red giants born with about {\boldmath$1\ms$}. In the LAMOST sample, the excess is concentrated in low-eccentricity orbits of 500--1,000~days. The wide orbits and the mass gained both indicate stable transfer from an initially heavier star, which recent models allow but classical stability criteria do not. In our sample, one in six apparently young $\alpha$-rich stars has a long-period companion in excess of the normal binary population, presumably the white-dwarf remnant of a red giant. This identifies stable mass transfer as an important channel for making old stars appear young.}

\section*{Introduction}
\noindent
Most thick-disc stars formed early in the history of the Milky Way\cite{Gallart2019,Montalban2021,XiangRix2022}. They are rich in $\alpha$ elements such as magnesium relative to iron (\arich{}). Asteroseismology confirms that most \arich{} giants are old\cite{SilvaAguirre2018,Miglio2021}. Yet some have masses so high that, had they evolved as single stars, they would be only a few billion years old\cite{Chiappini2015,Martig2015}. We call this single-star age the apparent age.

These apparently young giants move like old thick-disc stars\cite{Zhang2021}. Radial velocities, abundances, rotation and magnetic activity suggest that some gained mass through binary interaction\cite{Jofre2016,Jofre2023,HekkerJohnson2019,Yu2024}. Frequent radial-velocity variations and a lack of $s$-process enrichment led Matsuno et al.\cite{Matsuno2018} to propose low-mass red giants as donors. Finding the donor's remnant in a wide orbit would distinguish stable mass transfer from a merger\cite{Izzard2018}.

A red giant begins to transfer mass when it fills its Roche lobe, the region in which its gravity binds matter. As the giant loses mass to a lighter companion, its Roche lobe can shrink while its convective envelope expands\cite{Temmink2023}. The ensuing runaway can engulf the companion in a common envelope. Drag then draws the stars closer together and they may merge\cite{Ivanova2013}. If transfer remains stable, the giant can lose its envelope while the orbit stays wide.

Stable transfer makes three predictions for the binary that remains. First, the companion of the star that gained mass should have the mass of the exposed core. Second, the radius of the giant when it last filled its Roche lobe sets the orbital period\cite{Rappaport1995}. Third, tides in the extended envelope of the giant should have reduced the orbital eccentricity\cite{VerbuntPhinney1995}.

Blue stragglers are stars that are too massive for the age of their host cluster. In NGC~188 many have companions with masses typical of white dwarfs\cite{GellerMathieu2011}, several confirmed by a direct detection of the white-dwarf companion in the ultraviolet\cite{Gosnell2014}. Gaia astrometry has recently revealed thousands of white dwarfs orbiting field main-sequence stars at separations near 1~au\cite{Shahaf2024,ShahafDR4}. Their masses cluster near $0.6\ms$ and show little relation to orbital period\cite{ElBadry2024review,Yamaguchi2025}, but their progenitor masses are not known\cite{Ironi2025}. For the thick disc, two stellar clocks help narrow down which giants could have supplied the mass. The donor had to become a giant within the lifetime of the thick disc, yet transfer its envelope recently enough for the accretor to remain at its observed evolutionary stage today.

Gaia Data Release~4 (DR4) provides 66 months of astrometry\cite{GaiaMission2016,GaiaDR4Release,GaiaDR4Docs}. We can now ask whether apparently young \arich{} turn-off stars and subgiants have the companions and orbits expected after mass transfer.

\endgroup
We use 931 \arich{} turn-off stars and subgiants with apparent ages below 6~Gyr from the LAMOST--Gaia catalogue\cite{Xiang2024data} (\method{samples}{Samples}). At these stages the visible star is too small for tides to have substantially damped the eccentricity of an orbit of hundreds of days. A low eccentricity can therefore preserve evidence that the companion was once a giant.

\subsection*{An excess of companions near {\boldmath$0.5\ms$}}
Gaia detects 191 astrometric orbits among the 931 LAMOST stars. Could the high masses of the visible stars alone account for so many detections? We would expect only 81 from \apoor{} stars of similar mass and evolutionary stage observed under similar conditions (Supplementary Table~\ref{tab:rates}). Matched older \arich{} stars predict 89 (\method{controls}{Control groups}). Gaia thus detects more than twice as many binaries as either group predicts (Extended Data Fig.~\ref{fig:models}a,b).

\begin{figure}[!htb]
\centering
\includegraphics[width=\linewidth]{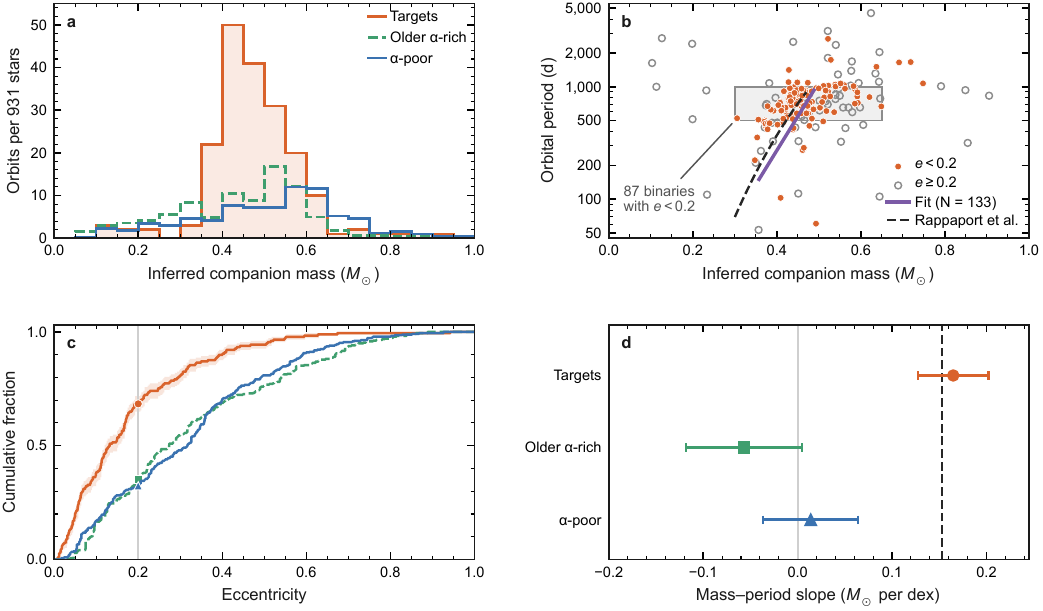}
\caption{\textbf{Low-eccentricity binaries cluster near a companion mass of \boldmath$0.5\ms$.}
\textbf{a}, Gaia detections per 931 stars in bins of $0.05\ms$, assuming negligible companion light. We compare apparently young \arich{} stars (orange) with matched older \arich{} stars (green) and \apoor{} stars (blue).
\textbf{b}, Orbital period versus companion mass for all 191 target binaries. Filled circles have $e<0.2$. The box marks 500--1,000~d and $0.30$--$0.65\ms$. The solid line fits 133 binaries at 150--932~d and $0.25$--$0.80\ms$ at all eccentricities.
\textbf{c}, Cumulative eccentricity distributions at 200--2,000~d. Panels \textbf{c} and \textbf{d} use the same colours as \textbf{a}. Symbols mark the fractions below $e=0.2$. Shading spans the central 68 per cent of 2,000 bootstrap samples.
\textbf{d}, Slopes of companion mass against log period over the fit range in \textbf{b}. Error bars show $1\sigma$ from 500 bootstrap fits. Dashed black lines in \textbf{b} and \textbf{d} show the relation of Rappaport et al.\cite{Rappaport1995} and its slope.}\label{fig:mass}
\end{figure}

The excess is concentrated near a companion mass of $0.5\ms$ (Fig.~\ref{fig:mass}a). The median for all 191 binaries is $0.46\ms$. These masses follow from the size and period of the orbit of the centre of light, the distance and the mass of the visible star, assuming the companion contributes negligible light (\method{orbits}{Orbits and companion masses}).

Light from a bright companion would reduce the size of the measured orbit. For LAMOST subgiants with inferred companion masses of $0.2$--$0.6\ms$, the radial-velocity amplitudes predicted from the astrometry agree on average with the measured amplitudes. This favours faint companions, but a faint main-sequence star can mimic a white dwarf of the same mass. The orbits offer two further tests.

\subsection*{Orbits shaped by red giants}
As a low-mass star ascends the red giant branch (RGB), its helium core grows and its envelope expands. A giant with a more massive core can fill its Roche lobe in a wider orbit. If transfer ends when the envelope is stripped, the more massive remnants should therefore have longer periods\cite{Rappaport1995}.

The inferred companion mass rises by $0.165\pm0.037\ms$ per decade in period, close to the predicted $0.153\ms$ (Fig.~\ref{fig:mass}b,d). The corresponding slopes for older \arich{} and matched \apoor{} stars are $-0.057\pm0.061$ and $0.014\pm0.050\ms$ per decade. The fit includes all eccentricities (\method{relation}{Testing the white dwarf mass--period relation}).

Tides in a giant's convective envelope become much more effective as its radius approaches the Roche-lobe radius\cite{VerbuntPhinney1995}. At periods of 200--2,000~d, 68 per cent of the target binaries have eccentricities below 0.2, compared with 35 per cent of the older \arich{} and 32 per cent of the \apoor{} controls (Fig.~\ref{fig:mass}c). The difference persists when we match the period distributions (\method{ecc}{Eccentricities}). Even among the 32 turn-off binaries, the median eccentricity across all periods is 0.13, against 0.35 for matched \apoor{} binaries at the same median companion mass of $0.50\ms$.

Tides can also act in a giant that never fills its Roche lobe. What links the low eccentricities to mass transfer is their concentration at the masses and periods expected for stripped giants. Near helium ignition, a $1\ms$ giant has a core of about $0.48\ms$ and can fill its Roche lobe in an orbit of about 1,000~d (\method{periods}{Orbital period distribution}). In the region of Fig.~\ref{fig:mass}b with periods of 500--1,000~d and companion masses of $0.30$--$0.65\ms$, 87 binaries have $e<0.2$. Matched \apoor{} stars predict 7.2. This region, chosen after inspecting the distributions, contains about 80 of the 110 excess detections.

\subsection*{A sharp decline beyond 1,000 days}
Could Gaia's sensitivity to orbital period explain why so many binaries cluster between 500 and 1,000~d? We simulate Gaia observations of the targets and controls separately\cite{ElBadry2024gaiamock} to correct for missed orbits and errors in mass and period (\method{selection}{Detection probability and companion fractions}). We include companions of $0.2$--$1.4\ms$ at all eccentricities. The peak near $0.5\ms$ persists after this correction (Extended Data Fig.~\ref{fig:models}c).

\begin{figure}[!htb]
\centering
\includegraphics[width=\linewidth]{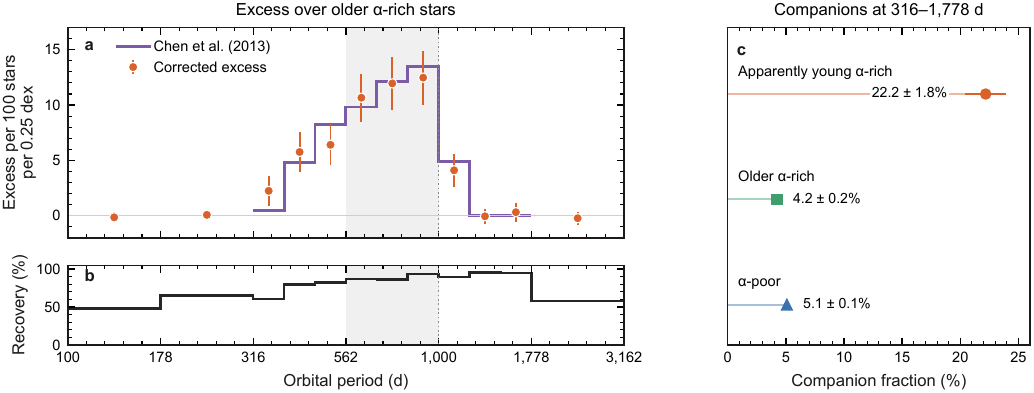}
\caption{\textbf{The companion excess drops sharply beyond 1,000 days while Gaia remains sensitive.}
\textbf{a}, Detection-corrected companion fraction of the targets minus that of older \arich{} stars. The nine bins at 316--1,778~d span $1/12$~dex each. We scale all bins to 0.25~dex. The purple curve gives the prediction of Chen et al.\cite{Chen2013} for long-period subdwarf B binaries, normalised to the excess at 316--1,778~d.
\textbf{b}, Recovery of simulated faint companions of $0.4$--$0.7\ms$ around the targets. Shading marks 562--1,000~d.
\textbf{c}, Companion fractions at 316--1,778~d for the full populations, weighted to the same mix of turn-off stars and subgiants. Panels \textbf{a} and \textbf{c} include $0.2$--$1.4\ms$ companions at all eccentricities. Error bars show $1\sigma$ from 200 Poisson realisations.}\label{fig:period}
\end{figure}

Relative to older \arich{} stars, we find 11.7 excess companions per 100 stars at 562--1,000~d and only 1.5 at 1,000--1,778~d (Fig.~\ref{fig:period}a). Across these equal intervals in log period, the excess falls by $10.2\pm1.5$ percentage points while the mean recovery rate for simulated $0.4$--$0.7\ms$ companions rises from 89 to 93 per cent (Fig.~\ref{fig:period}b).

A giant stripped near the RGB tip can become a subdwarf B (sdB) star before cooling as a white dwarf\cite{Han2002,Heber2016,Vos2020}. Chen et al.\cite{Chen2013} predict a similar rise and fall for long-period sdB binaries formed by stable transfer. Of the excess at 316--1,778~d, $65\pm5$ per cent lies at 562--1,000~d, compared with 66 per cent in their standard model. The periods alone cannot establish whether the stripped cores ignited helium.

At fixed core mass, metal-rich giants are larger and should leave wider orbits\cite{Vos2020}. Among 121 binaries with $0.30$--$0.65\ms$ companions and $e<0.2$, the median period rises from 675 to 788~d across $\mh=-0.45$. This difference disappears when we express each period as a fraction of the period predicted at the RGB tip. The median is then 0.69 in both groups. Only five systems exceed their predicted tip period. The tip radius thus appears to set the typical orbital scale, although the longest periods show little shift with metallicity.

Across the full period range of 316--1,778~d, companions are more than five times as common around apparently young \arich{} stars as around older \arich{} stars ($22.2\pm1.8$ versus $4.2\pm0.2$ per cent after correction for missed orbits, Fig.~\ref{fig:period}c). If the older stars trace the ordinary binary population, the excess accounts for about four in five companions to the apparently young stars in this period range.

\section*{Discussion}
\subsection*{Two stellar clocks point to solar-mass donors}
\begin{figure}[!htb]
\centering
\includegraphics[width=\linewidth]{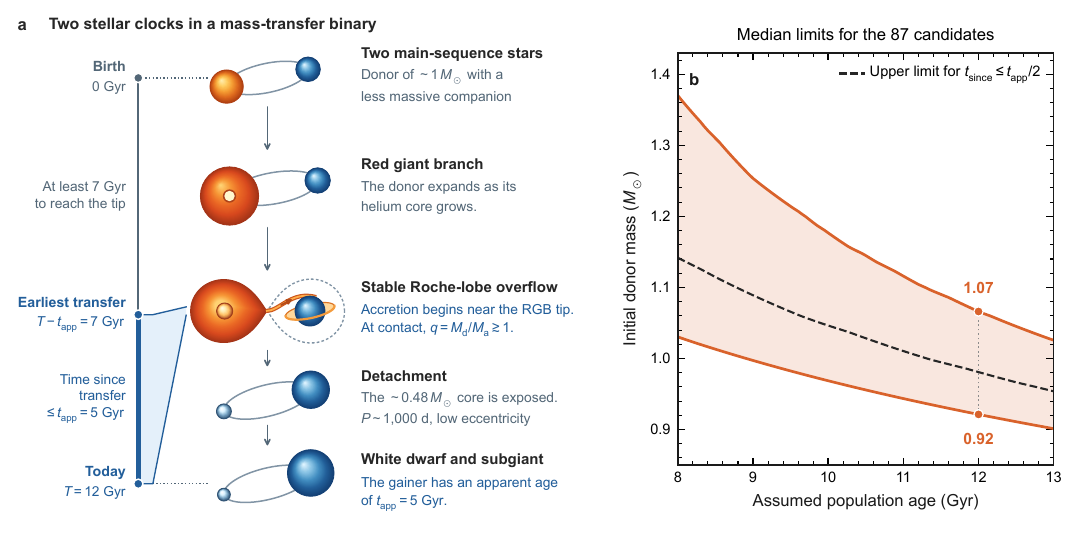}
\caption{\textbf{For a 12-Gyr thick disc, two stellar clocks place the donors' birth masses near \boldmath$1\ms$.}
\textbf{a}, A binary born 12~Gyr ago with a mass gainer of apparent age 5~Gyr. The blue interval shows when transfer could have occurred if the apparent age bounds the time since transfer. Only the time axis is to scale. The example assumes little wind loss before contact.
\textbf{b}, Median lower and upper limits for the 87 candidates in Fig.~\ref{fig:mass}b, assuming transfer near the RGB tip. The points mark the limits at 12~Gyr. The dashed curve shows the median upper limit if at most half the apparent age has elapsed since transfer.}\label{fig:clocks}
\end{figure}

The remnant mass tells us how far a donor climbed the RGB. It gives little information about its birth mass because low-mass giants reach helium ignition with nearly the same core mass. We can instead use the time the donor had to reach the RGB tip (Fig.~\ref{fig:clocks}a).

Consider a binary born 12~Gyr ago whose accretor now has an apparent age of 5~Gyr. If accretion fully replenished the hydrogen in its core, the accretor could have spent the past 5~Gyr evolving at its present mass. With less fresh hydrogen it would have reached its present stage sooner. Under this assumption, transfer occurred between 7 and 12~Gyr after birth. A star that took 7~Gyr to reach the RGB tip sets the upper limit on the donor's initial mass. One that took 12~Gyr sets the lower limit.

The velocities of the 191 LAMOST binaries imply a kinematic age of 12.1~Gyr (Extended Data Fig.~\ref{fig:kin} and \method{kin}{The kinematic age of the binaries}). For a 12~Gyr thick disc\cite{Zhang2021,XiangRix2022}, the two clocks point to donors born with about $1\ms$. Had the donors been much more massive, they would have reached the RGB tip so early that even fully rejuvenated companions would have evolved beyond their present stages. For the 87 candidates, the median lower and upper limits on the initial donor mass are $0.92$ and $1.07\ms$ (Fig.~\ref{fig:clocks}b). If at most half the apparent age has elapsed since transfer, the median upper limit falls to $0.98\ms$ (\method{clocks}{Stellar lifetimes and initial donor masses}).

\subsection*{How did these binaries remain wide?}
The donor was born with about $1\ms$ and its companion with even less. Unless winds reversed the mass ratio before contact, the giant transferred mass to a lighter companion. The wide orbits are difficult to reconcile with the extensive shrinkage expected in a common envelope\cite{Ivanova2013}. A giant can avoid runaway if its outer layers radiate heat rapidly enough as it loses mass\cite{Temmink2023}. If winds removed little mass before contact, the critical donor-to-accretor mass ratio for stable transfer must have exceeded the mass ratio at contact, $q_{\rm crit}>q\gtrsim1$, for at least some of these giants.

Giants stripped earlier on the RGB should leave shorter orbits if their cores grow little during transfer. Allowing stable transfer throughout the RGB predicts 8.6 excess companions per 100 stars at 100--316~d, where we find essentially none (Fig.~\ref{fig:period}a and \method{periods}{Orbital period distribution}). Restricting stable transfer to the upper RGB reproduces this deficit but misses the rise towards 1,000~d. The critical mass ratio may increase as the giant expands\cite{Ge2020,Temmink2023}. Alternatively, hydrogen shell burning during transfer could allow a giant that made contact earlier to grow a larger core and detach in a longer orbit.

\subsection*{How many apparently young stars gained mass?}
If older \arich{} stars represent the ordinary binary population and the excess companions are donor remnants, the $18\pm2$ percentage point excess at 316--1,778~d implies that roughly one in six apparently young \arich{} stars in the LAMOST sample gained mass through stable transfer in this period range alone.

Light from a companion can make the visible star appear younger. Even if we attribute 20 per cent of the $K_s$ light in every detected astrometric binary to the companion, we still find an excess of 13 percentage points when we reselect both age groups (\method{controls}{Control groups}).

Mass transfer can make an old star appear young\cite{Izzard2018,Miglio2021}. A star formation history inferred from these ages would place too many \arich{} stars at late times. Even after removing binaries with Gaia orbits, merger products and undetected binaries remain among genuinely young stars\cite{Lu2025,Lu2026}. The youngest apparent ages alone therefore cannot tell us when the thick disc stopped forming stars.

\bigskip
\section*{Methods}
\begingroup\small
\subsection*{Samples}\phantomsection\label{sec:samples}
We draw the LAMOST sample from the LAMOST--Gaia subgiant catalogue\cite{Xiang2024data}. We use its isochrone ages, masses and abundances. For binaries, we identify the catalogue mass with the mass $M_1$ of the visible primary. We select stars with temperatures of 5,000 to 6,500~K, surface gravities ($\log g$) of 3.4 to 4.2 and \feh{} of $-1.0$ to $-0.2$. The LAMOST $g$-band signal-to-noise ratio is at least 50 and the age uncertainty is below 20 per cent. We require positive parallaxes, masses and mass uncertainties. To remove unresolved pairs of similar brightness, we exclude stars whose absolute magnitude in the $K_s$ band from the parallax is more than 0.5~mag brighter than the spectroscopic estimate.

Stars above the line $[\alpha/\mathrm{Fe}]=\max(0.07-0.10\feh,\,0.10)$ are \arich{} and stars below it are \apoor{}, excluding stars within 0.03~dex of the line from both groups. We compare 931 \arich{} stars younger than 6~Gyr with 23,957 aged at least 8~Gyr. Stars with $\log g<3.9$ are subgiants (832 of the 931) and the others are turn-off stars.

For comparison, we use two samples of \arich{} giants (Extended Data Fig.~\ref{fig:giants}). We select 102 APOKASC-3 giants\cite{APOKASC} with asteroseismic ages below 6~Gyr and $\log g\geq2$, as seismic masses may be overestimated at lower gravities\cite{CaoPinsonneault2025}. We also select 733 APOGEE DR20 giants by their low carbon-to-nitrogen ratios (\cn{}), without an age cut. Low \cn{} can trace a higher mass at first dredge-up\cite{HekkerJohnson2019,Roberts2026}. We require $E(B-V)\leq0.4$\cite{Schlegel1998} and a mass estimate from DistMass\cite{StoneMartinez2024} for the APOGEE sample. The samples share 22 stars.

For both giant samples we use the unflagged APOGEE DR20 spectrum with the highest signal-to-noise ratio and require a ratio of at least 70. Giants with $[\alpha/\mathrm{M}]>0.135$ are \arich{} and those with $[\alpha/\mathrm{M}]<0.085$ are \apoor{}. We use APOKASC-3 seismic masses, gravities and ages, with ages of at least 8~Gyr for older \arich{} giants.

For the \cn{} selection we require RGB stars with positive Gaia parallaxes, temperatures of 4,000 to 5,200~K, $\log g$ of 2.0 to 3.0, $-1.0\leq[\mathrm{M/H}]\leq0.5$ and $G\leq17$. We use unflagged abundances and subtract the mean \cn{} of the 100 nearest \arich{} giants without a Gaia two-body or acceleration solution. We measure distances in $[\mathrm{M/H}]$, $\log g$ and temperature in units of 0.1~dex, 0.1~dex and 50~K. Low and normal \cn{} correspond to residuals below $-0.15$ and above $-0.10$~dex. DistMass uses carbon and nitrogen abundances to estimate masses on the corrected Mosser scale (\texttt{MASS\_COR\_MO}).

\subsection*{Orbits and companion masses}\phantomsection\label{sec:orbits}
A detected binary is a star with a Gaia DR4 orbital solution from astrometry, alone (\texttt{Orbital}) or combined with radial velocities (\texttt{AstroSpectroSB1})\cite{ArenouDR4Docs}. We count each star once, preferring the combined solution. We require a positive orbital parallax $\varpi$ and a measured angular semimajor axis $a_0$ of the orbit of the centre of light. We exclude \texttt{OrbitalPoorlyConstrained} solutions. If the companion emits negligible light, the centre of light follows the visible star. With the mass $M_1$ of the visible star and the period $P$, we then obtain the companion mass $M_2$ from
\begin{equation}
 \frac{M_2^3}{(M_1+M_2)^2}=\left(\frac{a_0}{\varpi}\right)^3
 \left(\frac{P}{\mathrm{yr}}\right)^{-2} M_\odot ,
\end{equation}
with $a_0$ and $\varpi$ in the same angular units.

For the LAMOST binaries we refit each orbit to the individual Gaia position measurements and to the radial velocities where at least three exist. We use a Gaussian prior on $M_1$ with the catalogue mass and its uncertainty as the mean and standard deviation, respectively. We retain 7,047 of 7,202 fits with periods within $5\sigma$ of the catalogue value and eccentricities below 0.95. The median ratio of refitted to catalogue-based companion mass is 1.000. The median fractional uncertainty falls from 7.4 to 5.2 per cent. For the remaining 155 LAMOST binaries we use the Gaia DR4 catalogue solutions.

A bright companion moves the centre of light towards it, and equation~(1) then gives too low a mass. For a subgiant with a main-sequence companion of the same age\cite{Bressan2012}, the inferred companion mass first rises with the true mass. It reaches a maximum near $0.6\ms$ and then falls. An inferred mass below $0.6\ms$ therefore has two main-sequence solutions, a faint star with about this mass and a brighter, more massive star.

Radial velocities help us distinguish the two solutions. For a faint companion, the orbit of the centre of light predicts the velocity semi-amplitude of the visible star. We compare this prediction with the measured value for 547 subgiants with combined solutions and inferred companion masses of 0.2 to $0.6\ms$. The median ratio of predicted to measured semi-amplitude is 0.98 in the lower half of this mass interval and 1.00 in the upper half. The brighter solution predicts about 0.6. The measured amplitudes thus favour faint companions.

\subsection*{Detection probability and companion fractions}\phantomsection\label{sec:selection}
We simulate Gaia observations with gaiamock\cite{GaiaArenou2023,ElBadry2024gaiamock} at the DR4 observation times and scan angles of each star. In LAMOST we use all targets and a random sample of the other stars. We draw dark companions with random orbital orientations. Their masses (0.05 to $1.5\ms$), the logarithms of their periods (10 to 10,000~d) and their eccentricities (0 to 0.8) have uniform distributions.

We fit simulated orbits only when the input orbit lowers $\chi^2$ by at least 10 relative to a five-parameter single-star model. We require $a_0/\sigma_{a_0}>5$ and $1<\log_{10}(P/{\rm d})<4.3$ for a detection. The smallest measured ratio in LAMOST is 5. We scale the simulated uncertainties in $a_0$ to those that Gaia reports as a function of magnitude (\hyperref[sec:calibration]{\textit{Calibration of Gaia's orbital selection function}}).

Gaia detects circular orbits more easily. We therefore weight each group's simulations by its eccentricity distribution. We estimate this distribution by dividing the observed counts in each eccentricity bin by the fraction recovered in that bin. Extended Data Fig.~\ref{fig:sens} shows the recovery rates as a function of orbital period.

Measurement errors move binaries between intervals of mass and period, and orbits with an overestimated size pass the detection threshold more often. From the simulations we estimate the probability that Gaia detects a companion from one interval of true mass and period and measures it in another. We use these probabilities to predict the counts in each observed interval and fit the companion fractions in the true intervals with a Poisson likelihood.

For the total companion fractions we use bins of $0.1\ms$ from 0.1 to $1.4\ms$ and 0.25~dex in period. We set the fraction to zero where the detection probability is 0.02 or less. We sum the fitted fractions over 0.2 to $1.4\ms$ and 316 to 1,778~d. The statistical uncertainty is the standard deviation of 200 fits to Poisson realisations of the predicted counts.

The simulations exclude $e>0.8$ (3.3 per cent of observed subgiant orbits). They do not include the LAMOST luminosity cut, which removes pairs of similar brightness and can remove stars whose parallax the orbital motion changes. The companion fractions apply to the LAMOST sample and not to a volume-limited population\cite{Xiang2024}.

\subsection*{Calibration of Gaia's orbital selection function}\phantomsection\label{sec:calibration}
At fixed magnitude and period the simulations generally give larger uncertainties than Gaia reports. We derive $\sigma_{a_0}$ from the curvature of $\chi^2$ in the simulations and from $a_0$ divided by its significance in Gaia. We compare medians in bins of $G$ and $\log_{10}P$ with at least ten observed and ten simulated detections. In each $G$ bin we take the geometric mean of the observed-to-simulated ratios, weighted by observed counts. We interpolate these factors in $G$ to rescale the simulated uncertainties.

For a reduction in $\chi^2$ of 10--20, at most 0.2 per cent of simulated binaries yield detections. We omit the additional GaiamockWrapper cuts because the parallax cut alone, $\varpi/\sigma_\varpi>\max[15,548-208\log_{10}(P/{\rm d})]$, would exclude 11.6 per cent of observed LAMOST orbits.

As a check on the simulated detection probabilities, we estimate how often companions would pass the significance cut alone. For Gaia orbits with $a_0<2$~mas and $a_0/\sigma_{a_0}>8$, we fit median $\log_{10}\sigma_{a_0}$ as a function of $G$ and $\log_{10}P$. Half the difference between the 84th and 16th percentiles of the residuals gives the scatter. For each target we draw 4,000 companions per period bin, uniform in $\log_{10}P$ and mass (0.4--0.7\ms). We draw log-normal uncertainties from this fit and count the fraction with $a_0/\sigma_{a_0}>5$. At 316--1,778~d the mean simulated detection probability in LAMOST is 0.89 times the empirical estimate. Because the empirical estimate omits failed fits, the difference does not directly measure the bias in the companion fraction.

\subsection*{Control groups}\phantomsection\label{sec:controls}
We compare apparently young \arich{} stars with two control groups to establish whether they have more companions than other \arich{} stars and than \apoor{} stars of similar mass.

We correct the full target and control groups separately for the detection probability of Gaia. We reweight the LAMOST control groups to match the evolutionary-stage distribution of the target sample (Supplementary Table~\ref{tab:fractions}).

We also compare detected binaries at fixed stellar mass without using simulations. For each target star we select the five nearest \apoor{} stars at the same evolutionary stage in LAMOST, with no use of orbits or ages. We measure Euclidean distances in units of 0.03~dex in log mass, 0.05~dex in $\log g$, 0.2~mag in $G$, 0.05~dex in log parallax and $5^\circ$ in absolute ecliptic latitude.

The expected number of detected binaries is the sum, over all target stars, of the fraction of the five matched stars with an orbit. The uncertainty of the excess is binomial and includes the weights of control stars that are selected more than once. The age limit of 6~Gyr has little effect in LAMOST. Limits of 5 to 8~Gyr give an excess of 9 to 12 detected binaries per 100 stars over matched \apoor{} stars.

We chose the range of mass, period and eccentricity for the 87 LAMOST binaries after inspecting the distributions in Fig.~\ref{fig:mass} and Extended Data Fig.~\ref{fig:models}a,b. For the older \arich{} controls in these panels we omit mass and match in $G$, surface gravity and absolute ecliptic latitude. The older stars predict 89 detections against 191 observed, and 8.6 against 87 in the restricted range. Adding parallax to the match selects unusually luminous older stars. The expected counts then rise to 206 and 51.4, respectively.

The LAMOST target subgiants are about 1~mag more luminous than the older \arich{} subgiants. To avoid a bias from companion light we predict the absolute Gaia magnitude of each subgiant from its spectroscopic parameters (robust scatter 0.21~mag in five-fold cross-validation). The brighter half of all 59,841 LAMOST subgiants (predicted magnitude below 2.93) contains 652 targets and only 104 older \arich{} stars (0.9 per cent of that group). Their companion fractions are $24\pm2$ and $23\pm5$ per cent, against 5.4 per cent for \apoor{} subgiants in this half. Using extinction-corrected photometric $M_G$ instead gives 120 older subgiants above the target median luminosity.

To avoid counting companion light, Xiang et al.\cite{Xiang2024} use spectroscopic absolute $K_s$ magnitudes for suspected binaries. This can overestimate the age of a mass gainer that is unusually luminous for its temperature and gravity.

We refit Yonsei--Yale isochrones\cite{Kim2002} to all 25,973 LAMOST \arich{} stars, retaining catalogue temperatures, abundances and masses. We combine dereddened 2MASS $K_s$ photometry with Gaia DR4 parallaxes corrected for the provisional zero point. We prefer orbital parallaxes and use distances from Xiang et al. when Gaia parallaxes are unavailable. We reapply both age cuts to stars with and without detected orbits.

Among the 992 bright \arich{} subgiants, candidate white dwarfs orbit about one star in twelve in both age groups (9 of 104 older stars and 56 of 652 young stars). Yet if the primary supplies all the $K_s$ light, all nine older candidates appear younger than 6~Gyr. We then find 87 candidates among 801 young stars and none among 75 older stars.

We reweight both evolutionary stages to estimate the full-sample excess. This is a sensitivity test, as the original simulations cover only 49 of the 989 new targets.

\subsection*{Orbital period distribution}\phantomsection\label{sec:periods}
We divide the LAMOST period range from 316 to 1,778~d into nine equal bins in $\log_{10}P$ (Fig.~\ref{fig:period}a). In each bin we subtract the detection-corrected companion fraction of the older \arich{} stars from that of the targets. We use the same bins for the models and plot all distributions per 0.25~dex.

To estimate uncertainties, we calculate the change in excess between adjacent period intervals in each of 200 Poisson realisations. In each realisation we also measure what fraction of the 316--1,778~d excess lies at 562--1,000~d.

Some apparently young \arich{} stars in our sample may have gained mass on the main sequence from red giants that later became sdB stars and then white dwarfs\cite{Han2002,Heber2016,Vos2020}. If the orbit changed little after detachment, the present period should be close to that during the sdB phase.

We therefore compare the observed excess with the period distribution predicted by Chen et al.\cite{Chen2013} for sdB binaries formed by stable Roche-lobe overflow (Fig.~\ref{fig:period}a, purple). Their model assumes Population~I abundances and a constant star formation rate over 15~Gyr. To compare shapes, we integrated the long-period branch of their Fig.~2 (solid curve) over our $\log_{10}P$ bins and normalised it to the LAMOST excess at 316--1,778~d.

To test how the onset of stable transfer affects the short-period distribution, we allow stable transfer from a donor core mass of $0.20\ms$ (entire RGB) or $0.40\ms$ (upper RGB only) until helium ignition. We normalise both models to the excess at 100--1,778~d.

In both models we assume that initial separations are uniform in $\log a$ and neglect orbital evolution before mass transfer. At fixed mass ratio, equal numbers of donors then fill their Roche lobes per logarithmic interval in radius. We assume that each donor continues to fill its Roche lobe until only the core remains and neglect core growth during transfer.

To convert donor radii into orbital periods, we interpolate single-star MESA tracks\cite{Paxton2011} for a donor lifetime of 9~Gyr to the metallicity of each binary. This lifetime measures the time from birth to envelope loss, which can precede the present by several billion years. We give equal weight to all target binaries within the grid. For LAMOST we derive \mh{} from \feh{} and [$\alpha$/Fe]\cite{Salaris1993}. The tracks give the giant radius as a function of core mass. Below $0.35\ms$ we extrapolate log radius linearly in core mass. Given the measured mass of the visible star, the Roche-lobe relation\cite{Eggleton1983} and Kepler's third law yield the period at detachment. At $\mh=-0.4$, helium ignition occurs at a core mass of $0.483\ms$ and a radius of $160\,R_\odot$. For a $1.2\ms$ visible star, the corresponding tip period is 1,086~d.

For the 121 LAMOST binaries in the metallicity test, the median orbital period rises from 675 to 788~d across $\mh=-0.45$, while the 90th percentile changes little (1,020 and 1,005~d, respectively). Dividing each period by the predicted tip period reduces the rank correlation with metallicity from 0.26 to 0.01. The longer typical periods of metal-rich systems are therefore consistent with the larger radii of their donors near the RGB tip.

\subsection*{Testing the white dwarf mass--period relation}\phantomsection\label{sec:relation}
Stable mass transfer from red giants should leave more massive white dwarfs in wider orbits. We compare the observed slope of companion mass against $\log_{10}P$ with the slope predicted by Rappaport et al.\cite{Rappaport1995} (Fig.~\ref{fig:mass}b,d). We adopt $R_0=4{,}950\,R_\odot$ in their analytic relation (equation 6), the value they obtained by fitting Population I and II giants together. A linear fit to this relation at 20 equally spaced white dwarf masses from 0.30 to $0.47\ms$ gives a slope of $0.153\ms$ per dex.

We fit the observed companion masses as a linear function of $\log_{10}P$ by least squares over periods of 150--932~d and masses of $0.25$--$0.80\ms$, including all eccentricities. Targets have unit weight and controls retain their matching weights. We estimate uncertainties from 500 bootstrap fits, drawing stars in proportion to their weights.

For the LAMOST targets, the measured slope of $0.165\pm0.037\ms$ per dex agrees with the predicted $0.153\ms$ per dex (Fig.~\ref{fig:mass}b,d). The matched \apoor{} controls show no significant trend ($0.014\pm0.050\ms$ per dex). Correlated errors of the orbital parameters and the lower sensitivity of Gaia to small orbits at short periods can bias the slope. Because the LAMOST excess is small below 316~d, we repeat the fit at 316--932~d. The target slope is nearly unchanged at $0.163\pm0.049\ms$ per dex, while the control slope is less tightly constrained ($0.010\pm0.116\ms$ per dex).

\subsection*{Eccentricities}\phantomsection\label{sec:ecc}
Tides should reduce eccentricity as a giant fills its Roche lobe\cite{VerbuntPhinney1995}. We compare eccentricity distributions at 200--2,000~d (Fig.~\ref{fig:mass}c) using the matching weights and the effective control sample sizes for the Kolmogorov--Smirnov tests.

In LAMOST, 68 per cent of target binaries have $e<0.2$, compared with 35 per cent of the older \arich{} and 32 per cent of the \apoor{} controls. The eccentricity distributions differ in both comparisons ($p<10^{-6}$). Matching the period distributions shifts control medians by at most 0.04. The lower target eccentricities persist, consistent with tidal damping.

\subsection*{The kinematic age of the binaries}\phantomsection\label{sec:kin}
The kinematics of the binaries test their age independently of their apparent ages. We use Gaia DR4 proper motions and radial velocities from the orbital solutions and distances from parallaxes corrected for the tentative DR4 parallax bias\cite{Lindegren2026}. As a reference, we use LAMOST--Gaia subgiants\cite{Xiang2024data} with relative age uncertainties below 20 per cent, excluding the targets, in intervals of 1~Gyr in catalogue age.

For each binary $i$, we use kernel density estimation\cite{Scott1992} to estimate the velocity distribution of each age interval $\tau$ at its Galactocentric radius $R_i$ and absolute height $|z_i|$. We infer the kinematic age of the population by maximising $\sum_i \ln p(\boldsymbol{v}_i\mid R_i,|z_i|,\tau)$, where $\boldsymbol{v}_i$ is the Galactocentric velocity of binary $i$. Conditioning on position accounts for differences in the spatial selection of the samples\cite{Zhang2025_age}.

The 191 binaries among the LAMOST targets have a kinematic age of 12.1~Gyr. A single age describes their velocities as well as a distribution of ages, so we do not resolve an age spread. At the same positions their velocities closely resemble those of subgiants aged 11.5 to 12.5~Gyr and differ from those of subgiants with their apparent ages (Extended Data Fig.~\ref{fig:kin}). We adopt a common age of 12~Gyr and vary it from 8 to 13~Gyr (Fig.~\ref{fig:clocks}b).

\subsection*{Stellar lifetimes and initial donor masses}\phantomsection\label{sec:clocks}
A more massive star reaches the tip of the RGB sooner. Consider two stars born together $T$ years ago. We assume the donor reached the tip after a time $\tau_{\rm tip}$ and lost its envelope. If accretion left the visible star with as much central hydrogen as a newly formed star of its present mass, the time since transfer could be as long as its apparent age $t_{\rm app}$. With less hydrogen it would reach its present stage sooner. Neglecting the duration of transfer, we therefore require
\begin{equation}
 T-t_{\rm app}\leq \tau_{\rm tip}\leq T .
\end{equation}
The star that reaches the tip at age $T$ gives the lower limit on the initial donor mass. The one that reaches it at $T-t_{\rm app}$ gives the upper limit.

We evaluate the two limits with single-star MESA tracks at the metallicity of each binary and plot the median limits for the 87 LAMOST candidates in Fig.~\ref{fig:clocks}b. The curves use the catalogue ages and metallicities and assume transfer near the RGB tip. They do not account for contamination by ordinary binaries.

At $T=12$~Gyr, the median limits are $0.921$ and $1.066\ms$. To isolate the contribution of random age errors, we keep the 87 stars fixed and draw 20,000 sets of apparent ages from independent Gaussians with the catalogue uncertainties, truncated at zero. The 16th and 84th percentiles of the median upper limit are $1.062$ and $1.069\ms$. The assumed degree of rejuvenation has a larger effect. Replacing $t_{\rm app}$ in equation~(2) by $t_{\rm app}/2$ reduces the median upper limit to $0.981\ms$.

\subsection*{Use of artificial intelligence}
J.L. used GPT-6.3 Astra and Claude Fable 5.2 to help draft the manuscript outline, analyse the relevant literature, write and review the analysis code, and check the results. The authors take full responsibility for the content of this paper, including the analysis and interpretation of the results.

\section*{Data availability}
The \href{https://gea.esac.esa.int/archive/}{Gaia Archive} provides the DR3 and DR4 source catalogues\cite{GaiaDR3Release,GaiaDR4Release}, the DR4 orbital and acceleration solutions (\texttt{nss\_two\_body\_orbit} and \texttt{nss\_acceleration\_astro}), the DR4 epoch astrometry and the RVS epoch radial velocities. The ages, masses and abundances for the LAMOST sample are from the \href{https://nadc.china-vo.org/res/r101467/?lang=en}{LAMOST--Gaia subgiant catalogue at the National Astronomical Data Center}. The APOGEE stellar parameters, RGB classifications, abundances and reddening values (\texttt{ebv\_sfd}) come from the \href{https://dr20.sdss.org/sas/dr20/spectro/astra/0.6.0/summary/}{SDSS DR20 Science Archive Server} (\texttt{astraAllStarASPCAP}, version 0.6.0). The DistMass masses are from the \href{https://data.sdss.org/sas/dr17/env/APOGEE_DISTMASS/}{SDSS DR17 value-added catalogue} (version 1.6.1). The asteroseismic masses, surface gravities and ages are from \href{https://cdsarc.cds.unistra.fr/viz-bin/cat/J/ApJS/276/69}{APOKASC-3 at VizieR (J/ApJS/276/69)}. We derive the matched samples from these data as described in \hyperref[sec:controls]{\textit{Control groups}}.

\section*{Acknowledgements}
J.~L. thanks Xuefei Chen for a particularly helpful discussion. J.~L. and H.-W. R. acknowledge support from the European Research Council through ERC Advanced Grant No.~101054731. Y.-S.~T. acknowledges a Humboldt Research Fellowship from the Alexander von Humboldt Foundation.
N.~H. acknowledges support from the Planning \& Budgeting Committee of the Israeli Council for Higher Education.

This work has made use of data from the European Space Agency (ESA) mission \textit{Gaia} (\url{https://www.cosmos.esa.int/gaia}), processed by the \textit{Gaia} Data Processing and Analysis Consortium (DPAC, \url{https://www.cosmos.esa.int/web/gaia/dpac/consortium}). Funding for the DPAC has been provided by national institutions, in particular the institutions participating in the \textit{Gaia} Multilateral Agreement.

This work made use of the data from LAMOST (Large Sky Area Multi-Object Fiber Spectroscopic Telescope, also known as the Guoshoujing Telescope) (\url{https://cstr.cn/31118.02.LAMOST}). LAMOST is a Chinese national mega-science facility, operated by National Astronomical Observatories, Chinese Academy of Sciences.

The Alfred P. Sloan Foundation and the participating institutions funded phases III, IV and V of the Sloan Digital Sky Survey (SDSS). The U.S. Department of Energy Office of Science also supported \href{https://www.sdss3.org/collaboration/boiler-plate.php}{SDSS-III} and \href{https://www.sdss4.org/collaboration/citing-sdss/}{SDSS-IV}. The National Science Foundation supported SDSS-III and \href{https://www.sdss.org/collaboration/citing-sdss/}{SDSS-V}, and the Heising-Simons Foundation supported SDSS-V. The University of Utah's Center for High Performance Computing provided support and computing resources for SDSS-IV and SDSS-V.

\section*{Author contributions}
J.~L. led the project, analysed the data and wrote the manuscript. H.-Y.~Z. contributed to the overall data analysis and led the work on kinematic ages. Y.-S.~T. analysed the data and co-wrote the manuscript. H.-W.~R., Y.-S.~T., Y.~W. and N.~H. contributed to scientific discussions. H.-W.~R., Y.-S.~T. and Y.~W. revised the manuscript.

\section*{Competing interests}
The authors declare no competing interests.
\endgroup

\begingroup
\linespread{1.00}\footnotesize
\setlength{\bibsep}{2.0pt}

\endgroup

\bigskip
\renewcommand{\figurename}{Extended Data Fig.}
\renewcommand{\theHfigure}{extended.\arabic{figure}}
\setcounter{figure}{0}
\begin{figure}[!htbp]
\centering
\includegraphics[width=\linewidth]{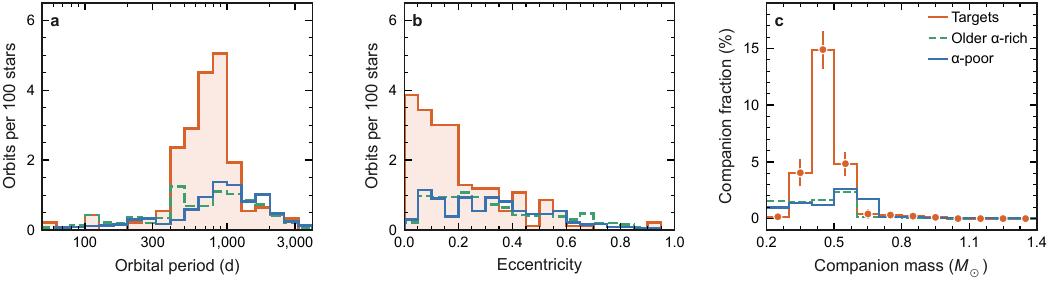}
\caption{\textbf{The companion mass peak near \boldmath$0.5\ms$ persists after correction for missed orbits.}
\textbf{a,b}, Gaia detections per 100 stars in bins of 0.1~dex in period and 0.05 in eccentricity. Orange histograms show the apparently young \arich{} stars in LAMOST. Green dashed and blue lines show matched older \arich{} and \apoor{} stars, respectively (\method{controls}{Control groups}).
\textbf{c}, Detection-corrected companion fractions for the full groups per $0.1\ms$ bin at 100--3,162~d. Error bars show $1\sigma$ from 200 Poisson realisations.}\label{fig:models}
\end{figure}

\begin{figure}[!htbp]
\centering
\includegraphics[width=\linewidth]{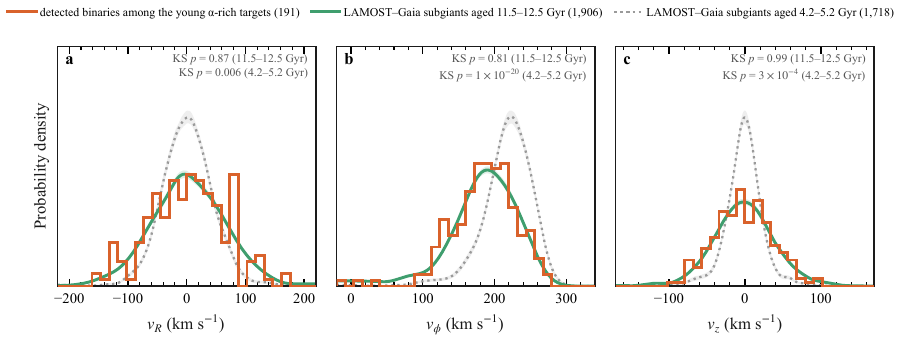}
\caption{\textbf{Apparently young \arich{} binaries move like 12-Gyr-old subgiants.}
Distributions of the Galactocentric radial (\textbf{a}), azimuthal (\textbf{b}) and vertical (\textbf{c}) velocities. Orange histograms show the 191 detected binaries among the apparently young \arich{} LAMOST targets. Green curves show LAMOST--Gaia subgiants aged 11.5 to 12.5~Gyr and grey dotted curves subgiants aged 4.2 to 5.2~Gyr. For each binary we select ten subgiants in each age interval around its Galactocentric radius and height. Curves are kernel density estimates of the subgiants, and bands span the 16th to 84th percentiles of 300 bootstrap samples of the binaries and their matched subgiants. The labels give two-sample Kolmogorov--Smirnov $p$-values.}\label{fig:kin}
\end{figure}

\begin{figure}[p]
\centering
\includegraphics[width=\linewidth]{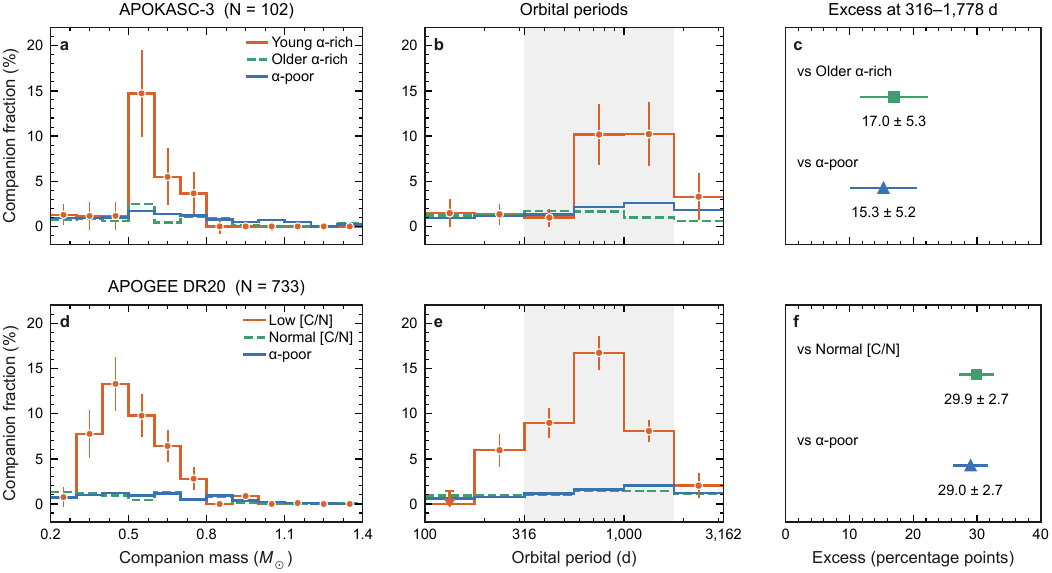}
\caption{\textbf{The excess of long-period companions extends to both samples of \arich{} giants.}
\textbf{a--c}, Apparently young and older \arich{} APOKASC-3 giants (orange and green).
\textbf{d--f}, Low- and normal-\cn{} \arich{} APOGEE giants (orange and green). Blue shows \apoor{} controls. The target samples share 22 giants. Fractions account for missed orbits and assume negligible companion light.
\textbf{a,d}, Fractions per $0.1\ms$ bin at 100--3,162~d.
\textbf{b,e}, Fractions per 0.25~dex for $0.2$--$1.4\ms$ companions. The arrow gives the upper limit of 1.84 events divided by the number of targets and the mean recovery probability for $0.3$--$0.4\ms$ companions.
\textbf{c,f}, Target minus control fractions at 316--1,778~d (shaded). The excess over \arich{} controls accounts for 79 and 89 per cent of target companions, respectively. Bars show $1\sigma$ from 200 Poisson realisations, with errors added in quadrature for differences.}\label{fig:giants}
\end{figure}

\begin{figure}[p]
\centering
\includegraphics[width=\linewidth]{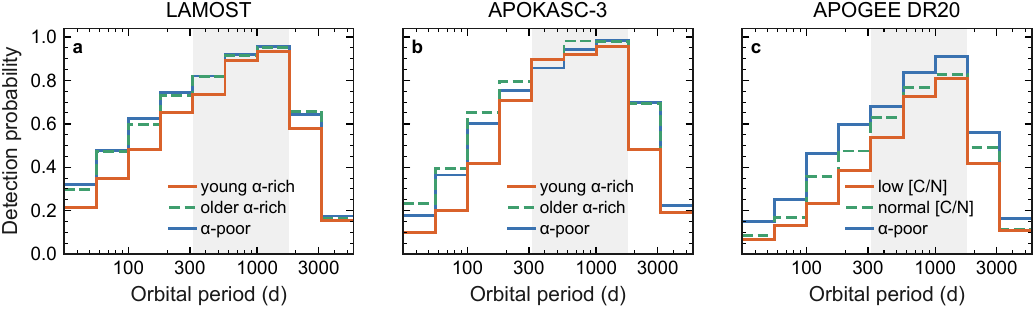}
\caption{\textbf{In all three samples, Gaia recovers most simulated orbits at 316--1,778 days.}
Detection probabilities for simulated dark companions of $0.4$--$0.7\ms$ in LAMOST (\textbf{a}), APOKASC-3 (\textbf{b}) and APOGEE DR20 (\textbf{c}) for the groups in Supplementary Table~\ref{tab:fractions}. Shading marks 316--1,778~d.}\label{fig:sens}
\end{figure}

\clearpage
\section*{Supplementary Information}
\setcounter{table}{0}
\renewcommand{\theHtable}{supplementary.\arabic{table}}
\renewcommand{\tablename}{Supplementary Table}
\captionsetup[table]{position=top}

\begin{table}[!ht]
\centering
\caption{\textbf{Companion fractions after correction for the detection probability.}
Fraction of stars with a companion of 0.2 to $1.4\ms$ at periods of 316 to 1,780~d, for companions that emit negligible light. $N$ is the number of stars and Mass is their median mass. Older \arich{} stars have ages of at least 8~Gyr. All APOKASC-3 groups have a surface gravity of $\log g\geq2$. Each LAMOST control group is weighted to the ratio of turn-off stars to subgiants among the target stars. Uncertainties are $1\sigma$.}\label{tab:fractions}
\small
\begin{tabular*}{.8\linewidth}{@{\extracolsep{\fill}}llrrc@{}}
\toprule
Sample & Group & $N$ & Mass ($M_\odot$) & Companion fraction (\%)\\
\midrule
LAMOST & young \arich &931&1.17&$22.2\pm1.8$\\
 & older \arich &23,957&0.91&$4.2\pm0.2$\\
 & \apoor &33,207&1.13&$5.1\pm0.1$\\
\addlinespace
APOKASC-3 & young \arich &102&1.32&$21.4\pm5.2$\\
 & older \arich &426&1.00&$4.4\pm1.1$\\
 & \apoor &3,117&1.29&$6.0\pm0.5$\\
\addlinespace
APOGEE & low-\cn{} \arich &733&1.23&$33.8\pm2.7$\\
 & normal-\cn{} \arich &12,304&0.97&$3.9\pm0.2$\\
 & \apoor &31,914&1.17&$4.8\pm0.1$\\
\bottomrule
\end{tabular*}
\end{table}

\begin{table}[!ht]
\centering
\caption{\textbf{Detected binaries of the target stars and of matched \apoor{} control stars.}
Control numbers are for \apoor{} stars matched in mass, evolutionary stage and observing conditions, scaled to the $N$ target stars. The excess is the difference per 100 stars, with $1\sigma$ uncertainties. The last two columns count binaries with a companion of 0.30 to $0.65\ms$, a period of 500 to 1,000~d and an eccentricity below 0.2.}\label{tab:rates}
\small
\begin{tabular*}{\linewidth}{@{\extracolsep{\fill}}lrrrrrr@{}}
\toprule
& &\multicolumn{3}{c}{All detected binaries}&\multicolumn{2}{c}{Restricted range}\\
\cmidrule(lr){3-5}\cmidrule(l){6-7}
Sample & $N$ & Observed & Control & Excess & Observed & Control\\
\midrule
LAMOST, young \arich &931&191&81.0&$11.8\pm1.4$&87&7.2\\
APOKASC-3, young \arich &102&24&8.6&$15.1\pm4.4$&6&1.4\\
APOGEE, low \cn{} &733&194&43.8&$20.5\pm1.7$&58&3.8\\
\bottomrule
\end{tabular*}
\end{table}

\end{document}